\documentclass[letterpaper]{article} %
\usepackage{aaai2027}
\usepackage[hyphens]{url}  %
\usepackage{graphicx} %
\usepackage{natbib}  %
\usepackage{caption} %
\usepackage{algorithm}
\usepackage{amsmath}
\usepackage{xcolor}
\usepackage{todonotes}
\usepackage{pgf}
\usepackage{newfloat}
\usepackage{listings}
\DeclareCaptionStyle{ruled}{labelfont=normalfont,labelsep=colon,strut=off} %
\floatstyle{ruled}
\newfloat{listing}{tb}{lst}{}
\floatname{listing}{Listing}

\usepackage{booktabs}

\title{QBF-Based Projected and Weighted Counting for Disjunctive Answer Set Programs with Head Cycles}
\author{
    Md Mohimenul Kabir\textsuperscript{\rm 1}\corresponding, Damiano Azzolini\textsuperscript{\rm 2}, Fabrizio Riguzzi\textsuperscript{\rm 3}
}
\affiliations{
    \textsuperscript{\rm 1}Monash University, Australia\\
    \textsuperscript{\rm 2}Department of Environmental and Prevention Sciences, University of Ferrara, Ferrara, Italy\\
        \textsuperscript{\rm 3}Department of Mathematics and Computer Science, University of Ferrara, Ferrara, Italy\\

    \{damiano.azzolini, fabrizio.riguzzi\}@unife.it
}

\usepackage{xspace}
\usepackage{flexisym}
\usepackage{cleveref}
\usepackage{amsmath,amssymb}
\usepackage{tikz}
\usepackage{tcolorbox}
\tcbuselibrary{skins,breakable}
\usepackage{lmodern}
\usepackage{algorithm}
\usepackage[noend]{algpseudocode}
\algnewcommand\algorithmicforeach{\textbf{for each}}
\algdef{S}[FOR]{ForEach}[1]{\algorithmicforeach\ #1\ \algorithmicdo}
\usepackage{graphicx} %
\usepackage{color}
\usepackage{amsmath}
\usepackage{amsthm}

\newcommand{\impl}{\ {:\!-}\  }
\newcommand\orh{\mbox{ ; }}

\newcommand{\pfs}{probabilistic facts}
\newcommand{\ass}{answer sets}
\newcommand{\as}{answer set}

\newcommand{\npclass}{$\mathsf{NP}$\xspace}

\DeclareMathOperator{\prob}{P}
\DeclareMathOperator{\lowerprob}{\underline{P}}
\DeclareMathOperator{\upperprob}{\overline{P}}

\newcommand{\copyop}[1]{\mathsf{Copy}(#1)}
\newcommand{\loopatoms}[1]{\mathsf{LA}(#1)}
\newcommand{\completion}[1]{\mathsf{Comp}(#1)}

\newcommand{\at}[1]{\mathsf{at}(#1)}
\newcommand{\var}[1]{\mathsf{Var}(#1)}
\newcommand{\Card}[1]{|#1|}
\newcommand{\qbfformula}[1]{\mathcal{G}(#1)}
\newcommand{\bcp}[1]{\mathsf{BCP}(#1)}
\newcommand{\qbfmatrix}{\ensuremath{\phi}}
\newcommand{\cnt}{\ensuremath{\mathsf{c}}}
\newcommand{\unit}{\ensuremath{\mathsf{u}}}
\newcommand{\free}{\ensuremath{\mathsf{f}}}
\newcommand{\scale}{\ensuremath{\mathsf{scale}}}
\newcommand{\comp}{\ensuremath{\phi\textprime\textprime}}
\newcommand{\qbfquantifier}{\ensuremath{\Pi}}
\newcommand{\algoname}{\ensuremath{\mathrm{QWAC}}\xspace}
\newcommand{\projset}{\ensuremath{\mathcal{X}}\xspace}
\newcommand{\fact}[1]{\mathtt{#1}}
\newcommand{\counter}[1]{\mathsf{Counter}(#1)}
\newcommand{\selectVar}[1]{\mathsf{SelectVar}(#1)}
\newcommand{\decompos}[1]{\mathsf{Decomposition}(#1)}

\newcommand{\ground}[1]{\mathsf{Ground}(#1)}

\newcommand{\cache}{\mathsf{Cache}}
\newcommand{\treemodelcnt}{\ensuremath{\mathsf{d4}\text{-}\mathsf{QBF}}\xspace}
\newcommand{\copyatom}[1]{#1\textprime}
\newcommand{\head}[1]{\mathsf{Head}(#1)}
\newcommand{\body}[1]{\mathsf{Body}(#1)}
\newcommand{\funcname}[1]{\psi(#1)}
\newcommand{\up}[2]{\ensuremath{{#1}|_{{#2}}}}
\newcommand{\true}{\textit{true}\xspace}
\newcommand{\false}{\textit{false}\xspace}

\newcommand{\probprogram}{\ensuremath{\mathcal{P}}\xspace}
\newcommand{\probfacts}{\ensuremath{F}\xspace}
\newcommand{\sharpaspsr}{SharpASP-SR\xspace}
\newcommand{\weight}{\ensuremath{w_\projset}\xspace}
\newcommand{\neutral}{neutral\xspace}
\newcommand{\weightI}[1]{\ensuremath{W_{#1}}\xspace}
\newcommand{\weightIapp}[2]{\ensuremath{\weightI{#1}(#2)}\xspace}
\newcommand{\projectionset}{\projset}
\newcommand{\selection}{\ensuremath{S}\xspace}
\newcommand{\world}{\ensuremath{\omega}\xspace}
\newcommand{\worlds}{\ensuremath{\Omega}\xspace}
\newcommand{\mc}[1]{\ensuremath{\mathrm{MC}(#1)}}
\newcommand{\pmc}[2]{\ensuremath{\mathrm{PMC}(#1,#2)}}
\newcommand{\pwmc}[3]{\ensuremath{\mathrm{PWMC}(#1,#2,#3)}}

\newcommand{\pincons}[1]{\ensuremath{\prob(\mathsf{incons(#1)})}}
\newcommand{\lpnot}{\mathrm{not \  }}
\newcommand{\weightfunc}[1]{\weightfuncshort(#1)}
\newcommand{\weightfuncshort}{\weight}
\newtheorem{example}{Example}

\newtheorem{proposition}{Proposition}
\newtheorem{theorem}{Theorem}

\newtheorem{corollary}{Corollary}

\begin{document}

\maketitle

\begin{abstract}
Disjunctive answer set programs are an expressive formalism capable of 
representing problems up to the second level of the polynomial hierarchy when head cycles  
are present.
This paper tackles the problems of (weighted) projected answer set counting of disjunctive answer set programs 
with head cycles and presents QWAC, a counting tool for solving them. 
Weighted projected 
answer set counting is essential for  inference in Probabilistic Answer Set Programming (PASP). 
Building on alternative characterizations of answer sets used in recent answer set counters, 
we encode answer sets as the satisfying assignments of a QBF formula projected onto the variables in the outermost existential block.
Using this QBF formulation, our counting tool QWAC follows the architecture of the top-down model counter d4-QBF.  
We evaluate QWAC against the systems clingo and PASTA for projected answer set counting 
and PASP inference on a benchmark dataset for phenotype robustness in systems biology. 
Our results show that QWAC substantially outperforms both systems. 
\end{abstract}

\section{Introduction}
\label{sec:introduction}
Answer Set Programming (ASP) \cite{brewka2011asp} is a knoweldge representation formalism that has found applications in many domains 
\cite{DBLP:journals/aim/ErdemGL16}.
When disjunction is allowed, ASP is 
capable of 
representing problems up to the second level of the polynomial hierarchy when head cycles  
are present.

Conunting the number of models of an answer set programs has recently received increasing attention \cite{HK2023,KCM2024,KCM2025} and is the subject of a competition \cite{Competition2021_23}.
Projected and weighted model counting finds applications for example in 
Probabilistic Answer Set Programming (PASP) under the credal semantics~\cite{cozman2020pasp}, that extends ASP~\cite{brewka2011asp} with ProbLog \pfs{}~\cite{DBLP:conf/ijcai/RaedtKT07,KM2023,KM2025}.

Early efforts in projected answer set counting relied primarily on enumeration~\cite{gebser2009projective,GKS2012}. 
Subsequent work on normal logic programs developed more scalable answer set counting techniques based on translations to \#SAT and related formalisms~\cite{aspmc_aij,KCM2024,ACMS2015,JN2011}.  
However, techniques designed for normal programs cannot generally be applied directly to disjunctive programs, except for {\em restricted program classes}~\cite{JWWWZX2016,FS2015,BAFP2017,ACMS2015a}.
More recently, subtraction-based techniques have been considered~\cite{KCM2025,HK2023}, 
but they do not directly extend to projected counting 
(since the subtraction-based approach relies on computing the \emph{overcount} and \emph{surplus}, it cannot be directly extended to projected counting). 
Although projected answer set counting for disjunctive programs has been studied using {\em tree decompositions} and {\em dynamic programming}~\cite{FH2019}, 
these approaches have not yet resulted in a practical general-purpose counter. 
{\em Loop formula}-based translations could also be used in principle, but they may incur an exponential blow-up for cyclic disjunctive programs~\cite{LL2003,LR2006}. 
We address this gap by {\em developing a practical projected answer set counter for disjunctive programs with head cycles}.

Currently, aspmc~\cite{aspmc_aij} is the state-of-the-art solver for PASP, representing the different tasks as Algebraic Model Counting~\cite{10.1016/j.jal.2016.11.031} problems and solving them using the well-known technique of Knowledge Compilation~\cite{DBLP:journals/jair/DarwicheM02} over a specific semiring~\cite{azzolini2025probabilistic,DBLP:journals/tplp/KieselTK22}.
However, aspmc is limited to normal rules only, thus it does not allow the full ASP syntax, namely, the use of disjunction (with head cycles).
Other PASP solvers such as PASTA~\cite{azzolini2022statistical} and  dPASP \cite{DBLP:conf/kr/GehGSMC24} rely on   projected enumeration, limiting their scalability.

Our main contribution is \algoname, a projected and weight answer set counter, for disjunctive programs with head cycles.
\algoname~builds on the {\em copy-based characterization} used in recent efficient answer set counters~\cite{KCM2024,KCM2025,Kabir2024} and encodes answer sets as satisfying assignments to the outermost existential variables of a QBF. 
In contrast to SharpASP-SR~\cite{KCM2025}, which reduces answer set counting to projected model counting over propositional formulas, our approach reduces projected answer set counting to projected counting over QBFs. 
We implement \algoname by adapting the top-down QBF model counter \treemodelcnt~to branch only on projection variables and extend the resulting algorithm with literal weights.
This enables the same framework to support projected answer set counting and inference in probabilistic answer set programming.
Our experimental evaluation demonstrates that \algoname~outperforms existing systems for projected answer set counting and PASP inference.

The remainder of the paper is organized as follows. 
\Cref{sec:background} provides the necessary background, 
\Cref{sec:qbf_formulation} introduces the QBF formulation of answer sets, 
\Cref{section:counting_algorithm} presents the \algoname~algorithm, 
\Cref{sec:experiments} presents the experimental evaluation, 
\Cref{sec:related} presents the literature review, 
and \Cref{sec:conclusion} concludes the work.  
\section{Background}
\label{sec:background}
We recall here the basic concepts of Propositional Logic, Quantified Boolean Formula, Answer Set Programming and Probabilistic Answer Set Programming.

\paragraph{Propositional Logic.}
A propositional \emph{variable} $v$ takes value either $0$ (\false resp.) or $1$ (\true resp.).  
A \emph{literal} $\ell$ is either a variable or its negation.
A \emph{clause} $C$ is a {\em disjunction} ($\vee$) of literals. 
A \emph{unit clause} is a clause with a single literal. 
A formula $\phi$ is said to be in \emph{conjunctive normal form (CNF)} if it is a conjunction ($\wedge$)
of clauses. We denote the set of variables of a propositional formula $\phi$ by $\var{\phi}$.

An assignment over a set $X$ of propositional variables is a mapping
$\tau: X \rightarrow \{0,1\}$.  For a variable $x \in X$, we define
$\tau(\neg{x}) = 1 - \tau(x)$. 
An assignment $\tau$ over $\var{\phi}$ is called a {\em model} of $\phi$, denoted by $\tau \models \phi$, if $\phi$ evaluates to \true under the assignment $\tau$, according to the propositional semantics.
A formula $\phi$ is satisfiable (SAT) if it has at least one model; otherwise, it is unsatisfiable (UNSAT). 

Given a CNF formula $\phi$ and a partial assignment
$\tau: X \rightarrow \{0,1\}$, where $X \subseteq \var{\phi}$, the
\textit{unit propagation} of $\tau$ under $\phi$, denoted by
$\up{\phi}{\tau}$, is obtained by removing every clause containing a literal made \true by $\tau$, 
and removing from the remaining clauses every literal made \false by $\tau$.
Unit propagation repeatedly applies this simplification whenever a unit clause $\{\ell\}$ occurs, 
assigning $\ell$ to \true, until no unit clause remains or an empty clause is derived. 
An empty clause represents an inconsistency or \false, whereas a CNF containing no clauses represents the constant \true. 

\paragraph{Quantified Boolean Formula (QBF).}
A quantified boolean formula (QBF) is of the form
$Q_1x_i \dots Q_nx_n.\phi$
where $Q_i \in \{\exists,\forall\}$ and 
$x_i$ are variables appearing in the formula $\phi$.
The quantifiers define the types of variables: if $Q_i = \exists$, then $x_i$ is an existential variable, universal otherwise. 
The truth value of a QBF is defined recursively: denote by $\phi[x=b]$ the formula obtained from $\phi$ by replacing every occurrence of $x$ by $b \in \{0,1\}$.
Let $Q = Q_1x_i \dots Q_nx_n$ and
$Q' = Q_2x_2 \dots Q_nx_n$.
Then, $Q_1x_i \dots Q_nx_n.\phi$ is \true if
i) $n = 0$ and $\phi$ is a \true formula; or
ii) $Q_1 = \exists$ and either $Q'.\phi[x_1 = 0]$ or $Q'.\phi[x_1 = 1]$ are \true; or
iii) $Q_1 = \forall$ and both $Q'.\phi[x_1 = 0]$ and $Q'.\phi[x_1 = 1]$ are \true.
Otherwise, $Q_1x_i \dots Q_nx_n.\phi$ is \false.

\paragraph{Answer Set Programming.}
A \textit{rule} $r$ is of the form
$h_1 \orh \dots \orh h_n \impl b_1, \dots, b_m$
where each $h_i$ is an \textit{atom} and each $b_j$ is a \textit{literal} (i.e., an atom or its negation, denoted by \textit{not}).
The disjunction of the $h_i$s is called \textit{head} while the conjunction of the $b_j$s is called \textit{body}.
We define $\head{r}$ and $\body{r}$ as  $\head{r}=\{h_1,\ldots,h_n\}$ and $\body{r}=\{b_1, \dots, b_m\}$.
A rule without a head is called \textit{constraint} while a rule with a single head atom and no body is called \textit{fact}.
If there is a rule $r$ such that $\Card{\head{r}} \geq 2$, then it is called {\em disjunctive} rule~\cite{EG1995}; otherwise, it is called {\em normal} rule. 
An answer set program P (we use again the acronym ASP), is a finite set of rules.
Let $\head{P}$ denote $\bigcup_{r\in P}\head{r}$.
Variables start with uppercase letters, while constants with lowercase letters, or numbers.
An atom/rule is called \textit{ground} if it does not contain variables.
Grounding is the process of replacing variables with constants, in all possible ways.
We denote the ground version of a program $P$ by $\ground{P}$.
We denote the Herbrand base  by $B_P$, and it contains all ground atoms which can be obtained from a program $P$.
We use the notation $\at{P}$ to denote the propositional atoms of program $\ground{P}$. 
The \textit{dependency graph} of the program $P$ is a labeled directed graph whose nodes are atoms in $B_P$.
Such a graph includes a positive (resp. negative) edge from $b$ to $h$ if there exists a rule $r \in \ground{P}$ such that $b$ (resp. $not \ b$) appears in the body of $r$ and $h \in \head{r}$.
A \textit{component} $C \subseteq B_{P}$ is a maximal set of atoms that are strongly connected (every vertex is reachable from every other vertex) in the positive dependency graph, i.e., the graph obtained from the dependency graph by considering only positive edges.
If there is a component $C$ in the dependency graph such that $\Card{C} \geq 2$, then the atoms of $C$ form loops and we call them {\em loop atoms} of $P$. 
The set of loop atoms of program $P$ is denoted by the notation $\loopatoms{P}$.
A program $P$ is 
\textit{head-cycle-free} (HCF) if there is no component $C$ such that there exists a rule $r \in \ground{P}$ where $a,b \in \head{r}$ and $a,b \in C$.

Given a program $P$, the {\em Clark Completion}~\citep{LL2003} translates an ASP program $P$ to a propositional formula $\completion{P}$. 
The formula $\completion{P}$ is defined as the conjunction of the following propositional subformulas:
\begin{enumerate}
    \item for each atom $a \in \at{P}$
    \[
        a \longleftrightarrow \bigvee_{r\in P,a \in \head{r}} (\body{r} \wedge \bigwedge_{x \in \head{r} \setminus \{a\}} \neg{x})
    \]
    \item for each rule $r\in P$ such that $\Card{\head{r}} = 0$
    \[
        \neg{\body{r}}
    \]
\end{enumerate}

After reviewing the syntax, we now focus on the semantics of ASP.
An \textit{interpretation} $I$ is a set of atoms such that $I \subseteq B_P$.
An atom $a$ is \true in an interpretation $I$ if $a\in I$; a literal $not\ a$ is \true in $I$ if $a \not \in I$.
If a literal $l$ is \true in an interpretation I, we write $I \models l$; $I \not \models l$ otherwise.
A rule $r$ is \textit{satisfied} w.r.t. $I$ ($I\models r$), if $I\models a$, with $a \in \{h_1, \dots. h_n\}$, or $I\not\models l$, with $l\in \{b_1, \dots, b_m\}$.
If $I \models r$ for each rule in the program, then $I$ is called a \textit{model}.
Given a model $M$, the reduct~\cite{DBLP:journals/ngc/GelfondL91} of $P$ w.r.t. $M$, denoted by $P^M$, is the program obtained from $P$ by first removing all rules having at least one negative body literal \false w.r.t. $M$, and then removing negative literals from the body of the remaining rules.
$M$ is an \textit{answer set} of $P$ if it is a minimal model (under set inclusion) of $P^M$.
We use $AS(P)$ to identify the set of answer sets of $P$. A program $P$ is \emph{consistent} if $AS(P)\neq \emptyset$.

Sometimes, not all the elements of an answer set are needed, so we can project the computed solution into a set of atoms.
That is, we would like to compute the \textit{projective solutions}~\cite{gebser2009projective} given a set of ground atoms \projectionset, represented by the set $AS_\projectionset(P) = \{A \cap \projectionset \mid A \in AS(P)\}$.

Given a program $P$,  the \emph{model count}  \mc{P} of $P$ is $\mc{P}=|AS(P)|$ and, given a set of ground atoms $\projectionset$, the \emph{projected model count} $\pmc{P}{
\projectionset}$ of $P$ and $\projectionset$ is  $\pmc{P}{
\projectionset}=|AS_\projectionset(P)|$.

Given a set of ground atoms $\projectionset$, let $\projectionset_L$ be the set of ground literals that can be built over $\projectionset$, i.e., $\projectionset_L=\projectionset\cup \{ \lpnot  a|a \in \projectionset\}$.
Consider a function $\weight : \projectionset_L\rightarrow R^{\geq 0}$ that assigns positive real numbers to ground literals from set $\projectionset$. Given an interpretation $I$, its weight $\weightIapp{\weight}{I}$ is defined as
$
\weightIapp{\weight}{I}=\prod_{a\in \projectionset\cap I}\weight(a)\prod_{a\in \projectionset\setminus I}\weight( \textit{not}\ a).
$
Given a  set of ground atoms $\projectionset$ and function $\weight: \projectionset_L\rightarrow R^+$, the \emph{projected weighted model count} $\pwmc{P}{
\projectionset}{\weight}$ of $P$, $\projectionset$ and $\weight$ is
$\pwmc{P}{\projectionset}{\weight}=\sum_{A\in AS_\projectionset(P)}\weightIapp{\weight}{A}$.

\paragraph{Probabilistic Answer Set Programming.}
A probabilistic answer set program (we also use the acronym PASP here) under the credal semantics (CS)~\cite{cozman2020pasp} is a tuple $\probprogram=(P,\probfacts)$ where $P$ is an ASP and $\probfacts$ is a set of ground \textit{\pfs{}} of the form $\pi :: a$, with $a$ an atom, $a\not\in \head{P}$ and $\pi \in [0,1]$ (representing the probability of evidence on $a$).
A PASP $\probprogram$ defines a set of ASP called \emph{worlds} obtained by adding to $P$ a subset of the atoms of the probabilistic facts in all possible ways.
A selection \selection is a subset of $\probfacts_\dagger$ where  $\probfacts_\dagger=\{a \mid \pi::a\in \probfacts\}$; a selection \selection identifies the world $P\cup S$.
Let  $\worlds=\{P\cup \selection \mid \selection\subseteq \probfacts_\dagger\}$: if $|\probfacts|=n$, then 
$|\worlds|=2^n$.
A world $\world\in\worlds$ is an ASP and we can compute $AS(\world)$.
For  $\pi::a\in \probfacts$, let $\weight: L_{\probfacts_\dagger}\rightarrow R^+$ be defined as: $\weight(a)=\pi$ and $\weight(\lpnot a)=1-\pi$.
Then, the probability $\prob(\world)$ of a world $\world=P\cup S$  is defined  as $\prob(\world)=\weightIapp{\weight}{S}$.

Given a ground literal $q$ called \textit{query}, its probability is characterized by a lower and an upper bound, $\lowerprob(q)$ and $\upperprob(q)$, respectively, computed as:
\begin{equation*}
    \lowerprob(q) = \sum_{\world \mid \forall A \in AS(\world), A \models q} \prob(\world)
\end{equation*}
\begin{equation*}
    \upperprob(q) = \sum_{\world \mid \exists A \in AS(\world), A \models q} \prob(\world)
\end{equation*}
The two bounds are due to the lack of assumptions on how the probability of a world is distributed over its \ass{}.

The definition of the  CS of~\cite{cozman2020pasp} assumed that each world of a PASP \probprogram is consistent. In this case, we say that \probprogram is consistent as well and, for any query $q$,   $\lowerprob(q) \leq \upperprob(q)$
and  $\lowerprob(q) = 1 - \upperprob(\lpnot q)$.
Otherwise,  inconsistency must be taken into account.  One approach~\cite{AzzBelKieRig25-TPLP-IJ}
considers the probability \pincons{\probprogram} that a program $\probprogram$ is inconsistent,  defined as $ \pincons{\probprogram} =\sum_{\world\in\worlds, AS(\world)= \emptyset}\prob(\world)$.
In this case  $\lowerprob(q) = 1 - \upperprob(\mathit{not} \ q) -  \pincons{\probprogram}$.
We can also define
\begin{equation*}
    \lowerprob^c(q) = \sum_{\world \mid AS(\world)\neq\emptyset, \forall A \in AS(\world), A \models q} \prob(\world).
\end{equation*}
Then $\lowerprob^c(q) =\lowerprob(q) -\pincons{\probprogram}$ and $\lowerprob^c(q) = 1 - \upperprob(\lpnot q)$ holds also if \probprogram is inconsistent.

Given a  program \probprogram and a query $q$, the problem of PASP inference consists of computing $\pincons{\probprogram}$,  $\lowerprob(q)$ and  $\upperprob(q)$.
To clarify, let us introduce a small program.

\begin{example}
\label{ex:running}
The following program has 2 \pfs{}, and so 4 possible worlds.
{\normalfont
\begin{lstlisting}
0.2::set(1).
0.3::set(2).
in(X) ; out(X) :- set(X).
f :- not in(1).
in(X) :- f, set(X).
\end{lstlisting}
}
Let us call
$s_0 = \{\}$, 
$s_1 = \{\fact{set(1)}\}$, 
$s_2 = \{\fact{set(2)}\}$, and
$s_3 = \{\fact{set(1)}, \fact{set(2)}\}$ the 4 possible selections, which generate the worlds $w_0$, $w_1$, $w_2$, and $w_3$,
associated with probabilities
$\prob(w_0) = (1-0.2) \cdot (1-0.3) = 0.56$,
$\prob(w_1) = 0.2 \cdot (1-0.3) = 0.14$,
$\prob(w_2) = (1-0.2) \cdot 0.3 = 0.24$, and
$\prob(w_3) = 0.2 \cdot 0.3 = 0.06$.
Consider the query $\fact{in(2)}$.
No \ass{} of $w_0$ and $w_1$ contain the query, so they do not contribute to its probability bounds.
$AS(w_2) = \{ \{\fact{f}, \fact{in(2)}, \fact{set(2)}\} \}$, so all (there is only one) \ass{} of $w_2$ contain the query, so there is a contribution to both the lower and upper bound.
$AS(w_3) = \{ \{ \fact{in(1)}$, $ \fact{out(2)}$, $ \fact{set(1)}$, $ \fact{set(2)}\}, \{ \fact{in(1)}$, $ \fact{in(2)}$, $ \fact{set(1)}$, $ \fact{set(2)} \} \}$.
Here, only one of the two \ass{} contains the query, so we have a contribution only to the upper bound.
Overall, $\lowerprob(\fact{in(2)}) = 0.24$ while $\upperprob(\fact{in(2)}) = 0.3$.
Here, $\pincons{\probprogram} = 0$, as every world has at least one \as{}.
\end{example}

\section{QBF Formulation of Answer Sets}
\label{sec:qbf_formulation}
In this section, we develop a QBF characterization of answer sets of disjunctive logic programs with head cycles. 
This characterization establishes a correspondence between answer sets of a program and satisfying assignments to the outer existential variables of the resulting QBF. 
This correspondence forms the basis of the projected counting algorithm introduced in~\Cref{section:counting_algorithm}.
The intuition of QBF characterization comes from the {\em copy operation} introduced in \sharpaspsr~\cite{KCM2025} and QBF formulation used in~\cite{EETW2000}.

\subsection{Revisit Copy Operation $\copyop{P}$}
We first recall the copy operation $\copyop{P}$ for disjunctive logic programs, introduced in \sharpaspsr~\cite{KCM2025}.
This operation provides an alternative characterization of answer sets and plays a central role in our QBF formulation.
Given an ASP program $P$, we introduce, for each loop atom $x \in \loopatoms{P}$, a fresh variable $\copyatom{x} \not\in \at{P}$,  
called the \emph{copy variable} of $x$.
The operator $\copyop{P}$ is the conjunction of the following implications:

\begin{enumerate}
\item \label{l1:type1} (type $1$) for every loop atom $x \in \loopatoms{P}$, $\copyop{P}$ contains the implication $\copyatom{x} \longrightarrow x$.
\item \label{l1:type2} (type $2$) for every rule $r = a_1 \orh \ldots \orh a_k \leftarrow b_1, \ldots, b_m, \textsf{not } c_1, \ldots, \textsf{not } c_n \in P$ such that 
  $\{a_1, \ldots a_k\} \cap \loopatoms{P} \neq \emptyset$, 
  $\copyop{P}$ contains the implication: $\funcname{b_1} \wedge \ldots \wedge \funcname{b_m} \wedge \neg{c_1} \wedge \ldots \wedge \neg{c_n} \longrightarrow \funcname{a_1} \vee \ldots \vee \funcname{a_k}$, where $\funcname{x}$ is a function defined as follows:
  $\funcname{x} = \begin{cases}
    \copyatom{x} & \text{if $x \in \loopatoms{P}$}\\
    x & \text{otherwise}\\
\end{cases}$
\item No other implications are included in $\copyop{P}$.
\end{enumerate}
Thus, no type~\ref{l1:type2} implication is introduced for a rule $r$ whose head does not contain a loop atom. 
In each type~\ref{l1:type2} implication, every loop atom occurring in the head or in the positive body is replaced by its corresponding copy variable. 

We slightly abuse notations and use $M$ to denote both an interpretation and the corresponding assignment over the variables $\at{P}$.
\sharpaspsr~also establishes the following alternative definition of answer sets for disjunctive logic programs (Lemma $3$ of~\cite{KCM2025}). 
\begin{corollary}
    \label{corollary:answer_set_definition}
    For a given program $P$ and each interpretation $M \subseteq \at{P}$ such that $M \models \completion{P}$,
    $M$ is an answer set of $P$ if and only if the formula $\up{\copyop{P}}{M} \wedge \bigvee_{x \in \loopatoms{P} \wedge M(x) = 1} \neg{\copyatom{x}}$ is UNSAT.
\end{corollary}

\subsection{QBF Formulation of Answer Sets}
Based on answer set definition in~\Cref{corollary:answer_set_definition}, we propose a QBF-based formulation of answer set existence problem. 
Let $V = \loopatoms{P}$ be the set of loop atoms of $P$ and let $\copyatom{V}$ be the corresponding set of copy variables introduced by $\copyop{P}$; i.e., 
$\copyatom{V} = \{\copyatom{x}|x \in V\} $.
Consider the following QBF formula: 
\begin{equation}
  \label{eq:qbf_eq_1}
  \begin{split}
  \qbfformula{P,\copyatom{V}} = &\exists \at{P} (\completion{P} \wedge\\
   &\forall \copyatom{V} [(\copyatom{V} < V) \longrightarrow \neg{\copyop{P}}])
   \end{split}
\end{equation}
where 
 $\exists \at{P}$ is a block of existential quantifiers, one for each atom of $P$,  $\forall \copyatom{V}$ is a block of universal quantifiers, one for each
atom in $\copyatom{V}$, and
 $(\copyatom{V} < V)$ denotes  {\em subset minimality}, i.e., the assignment to the copy variables $\copyatom{V}$ represents a strict subset of the assignment to the corresponding loop atoms $V$: 
\[
(\copyatom{V} < V) \equiv (\bigwedge_{x \in V} (\copyatom{x} \rightarrow x)) \wedge (\bigvee_{x \in V} (x \wedge \neg{\copyatom{x}}))
\]

Based on~\Cref{eq:qbf_eq_1}, we present the main idea of answer set existence problem. 

\begin{proposition}
  \label{prop:answer_set_existency}
  For a given program $P$ and each interpretation $M \subseteq \at{P}$,
  $M$ is an answer set of $P$ if and only if $\up{\qbfformula{P,\copyatom{V}}}{M}$ is SAT.
\end{proposition}

The proof of~\Cref{prop:answer_set_existency} follows from~\Cref{corollary:answer_set_definition}. The QBF formulation in~\Cref{eq:qbf_eq_1} and the results has close similarity with the QBF formulation proposed in answer set existence problem (Theorem $5$) in~\cite{EETW2000}. 
The main difference between \Cref{eq:qbf_eq_1} and their formulation is that we consider only loop atoms for subset minimality, whereas their formulation considered all variables for subset minimality. 
Additionally, we consider $\completion{P}$ in the QBF formulation, whereas their formulation considered only the program $P$, which is a conjunction of implications.

The formulation in~\Cref{eq:qbf_eq_1} has an $\exists \forall$ quantifier structure. 
If we convert the non-CNF part into CNF, we introduce auxiliary variables for sub-formulas depending on universally quantified variables. 
These variables are in the final existential quantifier, resulting in an $\exists \forall \exists$ QBF. 
The first ($\exists$) has variables $\at{P}$, the second ($\forall$) has only copy variables $\copyatom{V}$, and the third ($\exists$) has 
auxiliary variables for CNFization of the non-CNF sub-formulas of~\Cref{eq:qbf_eq_1}.
\section{Projected Weighted Answer Set Counting}
\label{section:counting_algorithm}
In this section, we propose the projected weighted answer set counting algorithm, \algoname (QBFs for projected Weighted Answer set Counting) from the QBF formulation (\Cref{eq:qbf_eq_1}), proposed in~\Cref{sec:qbf_formulation}.
\algoname~follows the top-down counting architecture of \treemodelcnt~\cite{CLPS2024} which builds on techniques used in the model counter D$4$~\cite{LM2017}.
We modify the algorithm of \treemodelcnt~to correctly compute projected weighted answer set count, given a QBF representation, presented in~\Cref{eq:qbf_eq_1}.

There are crucial differences between \treemodelcnt~and \algoname. 
\treemodelcnt~branches on variables from all quantification blocks sequentially, while \algoname branches only on projection variables, which belong to the outermost existential block of our QBF formulation (see \Cref{eq:qbf_eq_1}). 
When no projection variable remains in the residual formula, \algoname invokes a QBF solver to determine whether the current projected assignment can be extended to an answer set.

\paragraph{Notations.}
In the following discussion, we use the notations $\qbfquantifier$ and $\qbfmatrix$ to denote the quantifier prefix and matrix of the QBF formulation $\qbfformula{P,\copyatom{V}}$ (\Cref{eq:qbf_eq_1}), respectively.  
In the algorithm, we use the notations used in~\cite{CLPS2024}, for a quantifier prefix $\Pi$, the notation $\Pi^{\exists}_{Y}$ denotes the quantifier prefix obtained by removing all the existential variables that are not present in $Y$. 
We also use the notation $\Pi \setminus \{x\}$ to denote the quantifier prefix excluding variable $x$.

\begin{algorithm}[t]
	\caption{$\algoname(P, \projset, \weight)$}
	\label{alg:algoname_high_level_algo}
	\hspace*{\algorithmicindent} \textbf{Input:} ASP program $P$, weight function $\weightfuncshort$ and projection set $\projset \subseteq \at{P}$ \\
	\hspace*{\algorithmicindent} \textbf{Output:} projected weighted answer sets count

	\begin{algorithmic}[1]
        \Function{$\counter{\qbfquantifier.\qbfmatrix,\projset, \weightfuncshort, P}$}{}
            \If {$\qbfquantifier.\qbfmatrix$ is UNSAT} 
                \Return{$0$}	
            \EndIf
            \State $(\qbfmatrix\textprime, \mu) \gets \bcp{\qbfmatrix}$ \label{line:bcp}
            \If {$\exists v\in \loopatoms{P}$ s.t. $\{\copyatom{v}, \neg \copyatom{v}\} \cap \mu \neq \emptyset$}
                \Return{$0$}	\label{line:unit_clause_universal_var}
            \EndIf
            \State $\unit \gets \{\ell | \ell \in \mu \text{ and } \var{\ell} \in \projset\}$ \label{line:unit}
            \State $\free \gets \{x | x \in (\var{\qbfmatrix} \setminus \var{\qbfmatrix\textprime} \setminus \var{\mu}) \cap \projset\}$ \label{line:free}
            \State $\scale \gets \prod_{\ell \in \unit} \weightfunc{\ell} \times \prod_{x \in \free} (\weightfunc{x} + \weightfunc{\neg{x}})$ \label{line:calculate_weight}
            \State $\qbfquantifier\textprime \gets \qbfquantifier^{\exists}_{\var{\qbfmatrix\textprime}}$  \label{line:shrink}
            \If {$\var{\qbfmatrix\textprime} \cap \projset = \emptyset$} \label{line:base_case}
                \If {$\qbfquantifier\textprime.\qbfmatrix\textprime$ is SAT} 
                    \State \Return{$\scale$}	
                \Else
                    \State \Return{$0$}	
                \EndIf
            \EndIf
            \If {$\cache[\qbfmatrix\textprime] \neq \emptyset$}
                \State \Return{$\cache[\qbfmatrix\textprime] \times \scale$}
            \EndIf
            \State $\cnt \gets 1$
            \State $\gamma \gets \decompos{\qbfmatrix\textprime}$
            \If {$\Card{\gamma} > 1$}
                \ForEach {$\comp \in \gamma$}  
                    \State $\cnt \gets \cnt \times \counter{\qbfquantifier\textprime^{\exists}_{\var{\comp}}.\comp,\projset,\weightfuncshort,P}$ \label{line:decomposition}
                \EndFor
            \Else 
                \State $v \gets \selectVar{\projset \cap \var{\qbfmatrix\textprime}}$ \label{line:decide_var}
                \State $\cnt_1 \gets\counter{\qbfquantifier\textprime \setminus \{v\}.\phi\textprime_{|\{v\}}, \projset, \weightfuncshort, P}$
                \State $\cnt_2 \gets  \counter{\qbfquantifier\textprime \setminus \{v\}.\phi\textprime_{|\{\neg{v}\}}, \projset, \weightfuncshort, P}$
                \State $\cnt \gets \weightfunc{v}\times  \cnt_1 + \weightfunc{\neg{v}}\times\cnt_2$ \label{line:determinism}
            \EndIf
            \State $\cache[\phi\textprime] \gets \cnt$
            \State \Return{$\cnt \times \scale$}
	    \EndFunction
    \State compute QBF $\qbfformula{P,\copyatom{V}} = \qbfquantifier.\qbfmatrix$ from~\Cref{eq:qbf_eq_1} \label{line:qbf_formulation}
    \State \Return{$\counter{\qbfquantifier.\qbfmatrix, \projset, \weightfuncshort, P}$}
    \end{algorithmic}
\end{algorithm}

The counting algorithm of \algoname is presented in~\Cref{alg:algoname_high_level_algo}. The high-level architecture of \algoname is similar to \treemodelcnt. 
The algorithm takes a disjunctive logic program $P$, a projection set $\projset$, and weight function $\weightfuncshort$ over the projection variables. 
The algorithm computes the QBF formulation $\qbfformula{P,\copyatom{V}} = \qbfquantifier.\qbfmatrix$, according to~\Cref{eq:qbf_eq_1} (Line~\ref{line:qbf_formulation}). 
First, \algoname performs Boolean constraint propagation (BCP) on $\qbfmatrix$ to simplify the formula by repeatedly assigning its unit literals and propagating their consequences (Line~\ref{line:bcp}). 
The BCP returns $(\qbfmatrix\textprime, \mu)$, where $\qbfmatrix\textprime$ is the simplified formula and $\mu$ is the set of propagated {\em unit} literals. 
The BCP preserves the solutions of the residual formula. 
Now, if the set of unit literals contains the copy variable of a loop atom (the copy variables are also universal variables), then the QBF $\qbfquantifier.\qbfmatrix$ is false; thereby, the algorithm returns $0$ (Line~\ref{line:unit_clause_universal_var}). 
\algoname~then computes the weight contribution of projection variables eliminated during BCP (Line~\ref{line:unit},~\ref{line:free},~\ref{line:calculate_weight}). 
The set $\unit$ contains literals from projection variables whose truth values are fixed by unit propagation, while $\free$ contains {\em free} projection variables that have disappeared from the residual formula without being assigned. 
The factor $\scale$ accounts for both cases: a propagated literal $\ell$ contributes $\weightfunc{\ell}$ and a free variable $x$ contributes $\weightfunc{x} + \weightfunc{\neg{x}}$. 
Then \algoname~{\em shrinks} the quantifier level $\qbfquantifier$ by discarding existential variables not present in the simplified formula (Line~\ref{line:shrink}).   
The shrinking operation is a simplification of the shrinking operation used in~\cite{CLPS2024} for better cache use. 
Then \algoname~checks the base case of projected model counting (Line~\ref{line:base_case}): does the current component have any projection variables?  
If it does not contain any projection variable, then \algoname~invokes a QBF solver on the current residual formula to check its satisfiability. 
If the residual formula is satisfiable, \algoname~returns the residual count. Otherwise, \algoname~returns $0$.
Then \algoname~checks whether the same residual formula $\qbfmatrix\textprime$ is counted with different suffix earlier; if the same formula is computed earlier, then it returns the computed count from the $\cache$. 
$\cache$ is a global data structure to store the computed count to avoid the recomputation of the component. 
Then, the \algoname~checks whether the current component is decomposable into multiple components. 
If the component is decomposable, then it recursively invokes the counter on each disjoint component (Line~\ref{line:decomposition}).  
If the current component is not decomposable, then it assigns one of its projection variables present in the current component (Line~\ref{line:decide_var}). 
It recursively computes the counts of the two sub-components obtained by setting the selected variable to true and false, and then computes their weighted sum (Line~\ref{line:determinism}).

\paragraph{Branching Strategy.}
\algoname~partitions the formula by recursively conditioning on branching variables (Line~\ref{line:decide_var}) and the branching variable comes from the projection variables. 
After evaluating the partitioned sub-formulas, the algorithm combines both of the sub-counts. 
Our branching strategy differs from \treemodelcnt~; because \algoname branches only projection variables and invokes a QBF solver when no projection variables are present in the considered formula. 
In the implementation,  as in \treemodelcnt, we used the VSADS heuristic~\cite{SBBKP2004} to choose the branching variable.  

\paragraph{Caching.}
Caching is one of the key ingredients of off-the-shelf model counters~\cite{SBBKP2004,VDSRM2021}. 
In model counters, caching techniques store the model counts of sub-formulas to avoid the recomputation of the same sub-formula. 
Moreover, we have a quantifier level with each sub-formula, and the same sub-formula can be invoked with two different quantifier prefix levels.
To maximize the cache hit, \treemodelcnt~follows a canonical form of quantifier prefix by {\em reducing} irrelevant variables in the current quantifier prefix as much as possible
and stores the model count of reduced QBFs.  
In \treemodelcnt, the caching scheme has two parts: (i) reduce the QBF formula (BCP function) and shrink the quantifier prefix (shrink function)
(ii) recover the model count from reduced quantifier prefix (CountReduct function). 
We reuse the same caching mechanism: we reduce the QBF formula and shrink the quantifier prefix.  
In \algoname, the contribution of projection variables removed during simplification is recovered through the factor $\scale$, which accounts for both propagated and free projection variables.

\paragraph{Decomposition.}
Component decomposition is one of the key techniques for scalable model counters~\cite{Thurley2006,LM2017}. 
\algoname~uses a decomposition scheme (Line~\ref{line:decomposition}) similar to that of~\cite{CLPS2024}. 
While decomposing a formula into disjoint components, we retain in each component only the existential variables that occur in that component while keeping the universal quantifiers unchanged. 
We rely on Proposition $1$ of~\cite{CLPS2024}, which establishes that decomposition over disjoint sets of existential variables preserves the model count.
\begin{theorem}
\label{th:alg-corr}
Given an ASP $P$, a projection set \projset and a weight function \weight, $\pwmc{P}{\projset}{\weight}=\algoname(P, \projset, \weight)$.
\end{theorem}
\begin{proof}(sketch)
    By~\Cref{prop:answer_set_existency}, every answer set $M$ of $P$ corresponds to a satisfying assignment to the outermost existential variables of~\Cref{eq:qbf_eq_1}, and vice versa.
    Consequently, the distinct projections of answer sets onto $\projset$ coincide with the assignments to $\projset$ that can be extended to  assignments satisfying~\Cref{eq:qbf_eq_1}.
\end{proof}

\section{Applications of \algoname}

Here we show some applications of \algoname in the context of MC, PMC and PASP inference. 

\begin{theorem}
\label{th:mc-pmc}
Given an ASP $P$, a projection set \projset, let $\neutral :\at{P}_L\rightarrow R^+$ be defined as
$\neutral(l)=1$ for all $l\in \at{P}_L$. Then
\begin{enumerate}
\item $\mc{P}=\algoname(P, B_P, \neutral)$
\item $\pmc{P}{\projset}=\algoname(P, \projset, \neutral)$
\end{enumerate}
\end{theorem}
\begin{proof}
Follows from Theorem \ref{th:alg-corr} and the fact that weight function $\neutral$ assigns weight 1 to any (projected) AS.  
\end{proof}

Given a set of probabilistic facts \probfacts, let $\probfacts^\vee$ be $\{a;a^* \mid \pi::a\in \probfacts\}$, where $a^*$ is a new propositional atom, i.e., 
$\probfacts^\vee$ is a set of disjunctive facts, one for each probabilistic fact.

\begin{theorem}
\label{th:pasp}
Given a PASP $\probprogram=(P,\probfacts)$ and a query $q$, then
\begin{enumerate}
\item $\pincons{\probprogram}=1-\algoname(P\cup\probfacts^\vee, \probfacts^\dagger, \weight)$
\item $\lowerprob(q)=1-\algoname(P\cup\probfacts^\vee\cup \{\impl q\}, \probfacts^\dagger, \weight)$
\item $\lowerprob^c(q)=\algoname(P\cup\probfacts^\vee, \probfacts^\dagger, \weight)-\algoname(P\cup\probfacts^\vee\cup \{\impl q\}, \probfacts^\dagger, \weight)$
\item $\upperprob(q)=\algoname(P\cup\probfacts^\vee\cup \{\impl \lpnot q\}, \probfacts^\dagger, \weight)$
\end{enumerate}
\end{theorem}
\noindent The proof is deferred to the Appendix.

\section{Experimental Evaluation}
\label{sec:experiments}

The experiments were performed on a cluster equipped with AMD EPYC $9454$ CPUs and Rocky Linux release $9.2$ (Blue Onyx), and run on a single core.
The memory and time limit were set to $16$ GB and $5,000$ seconds, respectively.

We considered a 
benchmark dataset for phenotype robustness in systems biology~\cite{mohimenul_2026_19665913}
proposed in~\cite{DBLP:conf/cp/KabirTPM25}. The dataset consists of 241 ASP instances, all with head cycles.
Each instance includes directives of the form \verb|#project a.| for each atom \texttt{a} in the projection set.
Moreover, each instance contains $3$ constraints with a single atom in the body.
The experiments on MC and PMC were run on the programs without the constraints.
The experiments on PASP inference were run by generating a PASP from each ASP instance  by adding
the probabilistic fact \texttt{0.5::a.} for each directive  \verb|#project a.| and by using 
\texttt{not q}  as query, where \texttt{q} is the atom
in the body of the first constraint. Our implementation is available at: \url{https://github.com/mahi045/d4-ASP}.

We compare \algoname with Clingo v$5.8.0$~\cite{gebser2019clingo} for PMC, sharpASP-SR~\cite{KCM2025}  for MC and PASTA (commit \texttt{ba2a92b})
 ~\cite{azzolini2022statistical} for PASP inference. 
Clingo was run with the options \verb|-n 0 --quiet=1|, with the addition of \verb|--project=project| for PMC, while PASTA with the option \verb|--no-stop-if-inconsistent| to avoid stopping if an inconsistent world is encountered.
We use the  PAR-2 score~\cite{FROLEYKS2021103572} defined as the average of the instances of the  amount of time (in seconds) it took the solver to solve a particular instance and twice the time limit, if the instance was not solved, thus lower scores are better. We also draw cactus plots~\cite{DBLP:conf/issac/BrainDG17}.

\begin{figure}[t]
\centering

\resizebox{0.7\columnwidth}{!}{
 \input{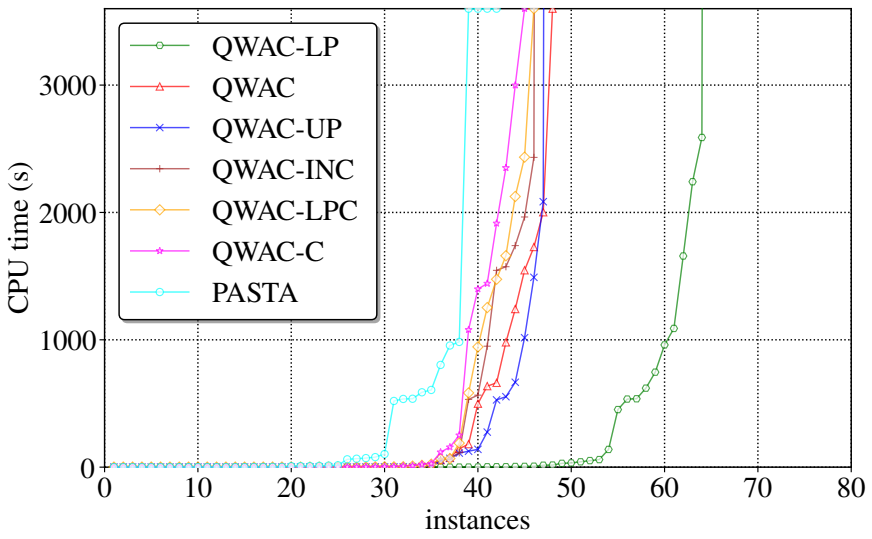}
}
\caption{Cactus plot of PASP inference.}
\label{fig:exp:PASP}
\end{figure}

Tables~\ref{tab:exp:PMC},~\ref{tab:exp:MC} and~\ref{tab:exp:PASP} report the PAR-2 score, the number of solved instances and the number of out-of-memory errors for each system while Figures ~\ref{fig:exp:PMC},~\ref{fig:exp:MC} and~\ref{fig:exp:PASP}  show cactus plots for the PMC, MC and PASP problems, respectively. 
From Table~\ref{tab:exp:PMC} and Figure ~\ref{fig:exp:PMC} we can see that \algoname distinctly improves over Clingo, with 19 more solved instances and a difference of 845 PAR-2
points. The use of memory is limited, as  execution stopped for an out-of-memory error only  on 2 instances.
Table~\ref{tab:exp:MC} and Figure~\ref{fig:exp:MC} show the performance gap with respect to  sharpASP-SR when performing MC and provide a 
measure of the price \algoname pays for the additional functionality of projected counting, which is not possible with sharpASP-SR.
Lastly, Table~\ref{tab:exp:PASP} and Figure~\ref{fig:exp:PASP} present the results for PASP inference, where we computed with \algoname various combinations of probability values:
\begin{itemize}
\item QWAC-LP: computation of $\lowerprob(q)$ (1 call to \algoname)
\item QWAC-LPC: computation of $\lowerprob^c(q)$ (2 calls to \algoname)
\item QWAC-UP: computation of $\upperprob(q)$ (1 call to \algoname)
\item QWAC:  computation of $\lowerprob(q)$ and  $\upperprob(q)$ (2 calls to \algoname)
\item QWAC-INC: computation of $\pincons{\probprogram}$ (1 call to \algoname)
\item QWAC-C: computation of $\lowerprob^c(q)$ and  $\upperprob(q)$ (3 calls to \algoname)
\item PASTA: computation of $\lowerprob^c(q)$ and  $\upperprob(q)$ using PASTA 
\end{itemize}
Comparing PASTA with QWAC-C, which is the closest configuration, \algoname improves on PASTA, with the added advantage that we can use \algoname 
to compute only a subset of the probability values, obtaining even better results.

\begin{table}[t]
\caption{Results of projected model counting.}
\label{tab:exp:PMC}
\centering
\begin{tabular}{|l|r|r|r|}
\hline
Algorithm & PAR-2 & Solved & OOM  \\
\hline
QWAC & 5,511 & 109 & 2 \\
clingo & 6,356 & 90 & 0 \\
\hline
\end{tabular}
\end{table}

\begin{table}[t]
\caption{Results of model counting.}
\label{tab:exp:MC}
\centering
\begin{tabular}{|l|r|r|r|}
\hline
Algorithm & PAR-2 & Solved & OOM  \\
\hline
QWAC & 6,312 & 90 & 0 \\
sharpASP-SR & 156 & 241 & 0 \\
clingo & 6,907 & 75 & 0 \\
\hline
\end{tabular}
\end{table}

\begin{table}[t]
\caption{Results of PASP inference.}
\label{tab:exp:PASP}
\centering
\begin{tabular}{|l|r|r|r|}
\hline
Algorithm & PAR-2 & Solved & OOM  \\
\hline
QWAC-LP & 7,394 & 64 & 5 \\
QWAC-LPC & 8,151 & 46 & 1 \\
QWAC-UP & 8,079 & 47 & 0 \\
QWAC & 8,067 & 48 & 0 \\
QWAC-INC & 8,139 & 46 & 2 \\
QWAC-C & 8,199 & 45 & 2 \\
PASTA & 8,354 & 42 & 0 \\
\hline
\end{tabular}
\end{table}

\begin{figure}[t]
\centering
\resizebox{0.7\columnwidth}{!}{
 \input{PMC.pgf}
}
\caption{Cactus plot of projected model counting.}
\label{fig:exp:PMC}
\end{figure}

\begin{figure}[t]
\centering
\resizebox{0.7\columnwidth}{!}{
 \input{MC.pgf}
}
\caption{Cactus plot of model counting.}
\label{fig:exp:MC}
\end{figure}

\section{Related Work}
\label{sec:related}

\paragraph{Probabilistic Answer Set Programming.}
Closely related to the credal semantics there is the smProbLog semantics~\cite{totis_de_raedt_kimmig_2023}, which distributes uniformly the probability of a world over the \ass{}, assumption which is missing with the CS.
Apart from this, the structure of the programs are the same.
The L-credal semantics~\cite{DBLP:conf/kr/RochaC22} extends the CS with a third truth value (``undefined'') and overcomes the requirement of having at least one \as{} per world of the CS.
A different approach is the one of LPMLN~\cite{lee_talsania_wang_2017}, which allows attaching weights (possibly infinite) to ASP rules.
Then, the probability of a query is given by dividing the sum of the weight of the \ass{} with the query in it over the sum of the weights of all \ass{}.
Attaching weights to \ass{} is also possible with weak constraints~\cite{DBLP:journals/tkde/BuccafurriLR00}, and the relation between these, LPMNL, and another proposal called P-log~\cite{DBLP:journals/tplp/BaralGR09} is explored in~\cite{lee2017lpmln}.
The CS extends the Distribution Semantics (DS)~\cite{DBLP:conf/iclp/Sato95}: under the DS, each world is required to have exactly one \as{} (which coincides with the well-founded model~\cite{well-founded}), so the lower and upper probabilities coincide.
On the implementation side, the PASTA solver~\cite{azzolini2022statistical} allows inference in PASP allowing the whole ASP syntax, and it is based on projected enumeration.
On the other hand, aspmc~\cite{aspmc_aij} is based on knowledge compilation~\cite{DBLP:journals/jair/DarwicheM02}, thus its much more efficient, but it is restricted to normal rules only and does not support disjunctive rules.
Other solver exists, but do not target the language we consider here: cplint~\cite{cplint_ia_2017} and ProbLog~\cite{DBLP:conf/ijcai/RaedtKT07} target the DS, while plingo~\cite{plingo} also supports LPMLN.

\paragraph{Projected Answer Set Counting of Disjunctive Programs.}
The answer set counting for normal logic programs is $\mathsf{\#P}$-complete~\cite{valiant1979}, while for disjunctive 
logic programs, it is $\mathsf{\# \cdot coNP}$~\cite{FHMW2017}. 
Under standard complexity theoretic assumptions, counting answer sets of disjunctive programs is therefore harder than counting answer sets of normal programs. 
Projected answer set counting for disjunctive logic programs is harder still: it is $\mathsf{\# \cdot \Sigma_{2}^{p}}$-complete~\cite{FH2019}.
Determining whether a normal program has an answer set is {\npclass}-complete
~\cite{MT1991}, whereas the same problem for disjunctive programs is 
$\mathsf{\Sigma_{2}^{p}}$-complete~\cite{EG1995}. 
Consequently, unless the polynomial hierarchy collapses, there is no 
polynomial-time translation from disjunctive programs to 
normal programs that preserves the number of answer sets
~\cite{Zhou2014,JWWWZX2016}.

Most practical work on answer set counting has focused on normal logic programs~\cite{EHK2021,aspmc_aij,KCM2024,ACMS2015,FGHR2024}. 
Early approaches relied primarily on enumerations or projected enumeration~\cite{GKS2012,gebser2009projective}. 
More recently, subtraction-based techniques have enabled practical counting for disjunctive programs~\cite{KCM2025}, 
but these techniques do not directly extend to projected counting.
Projected answer set counting has also been studied theoretically~\cite{FH2019,FHN2022}. 
Kabir et al.~\shortcite{KESHFM2022} explored hashing-based techniques for developing an {\em approximate} answer set counter ApproxASP.
However, to the best of our knowledge, no practical general-purpose projected answer set counter for disjunctive programs with head cycles has been developed.

\section{Conclusion}
\label{sec:conclusion}
We have presented \algoname, an algorithm for weighted \textit{projected model counting of disjunctive answer set programs 
with head cycles},
which adapts the top-down model counter d4-QBF by means of an encoding of answer sets as the satisfying assignments of a QBF formula projected onto the variables in the outermost existential block.
Our experimental evaluation shows that
\algoname substantially outperforms
existing solvers for 
projected model counting and
inference.

\section*{Acknowledgments}
DA and FR are members of the Gruppo Nazionale Calcolo Scientifico -- Istituto Nazionale di Alta Matematica (GNCS-INdAM). 
MK is employed by Monash University, Australia, where he conducted this research.

\bibliography{aaai2027}
\clearpage
\appendix
\section{Detailed Proofs}
\subsection{Proof Sketch of~\Cref{th:alg-corr}}
\begin{proof}(sketch)
    By Proposition~$1$, an interpretation $M \subseteq \at{P}$ is an 
    answer set of $P$ if and only if the residual QBF 
    $\up{\qbfformula{P,\copyatom{V}}}{M}$ is \true.
    Therefore, the distinct projections of the answer sets of $P$ onto
    $\projset$ coincide with the assignments to $\projset$ that can be extended 
    to assignments over $\at{P}$ for which the resulting QBF is \true.

    We show, by induction on the recursive calls to $\counter{}$, 
    that each call returns the weighted sum of all assignments 
    to the remaining projection variables that can be extended 
    to a satisfying assignment of the residual QBF. If the residual 
    QBF is unsatisfiable, the corresponding set of assignments 
    is empty and the algorithm correctly returns $0$. 
    The $\bcp{}$ function preserves the truth of the residual QBF. 
    If propagation produces a unit literal over a universally 
    quantified copy variable, the QBF is false, since one 
    assignment to that universal variable violates the corresponding unit clause.
    After $\bcp{}$, each propagated projection literal $\ell$ contributes $\weightfunc{\ell}$ and 
    each free projection variable $x$ contributes $\weightfunc{x} + \weightfunc{\neg x}$.
    The weight contribution is in \scale.

    If no projection variable remains, the residual QBF solver determines 
    whether the current projected assignment has an extension. 
    The algorithm returns \scale~if such an extension exists and $0$ otherwise. 
    Caching only reuses the previously computed value of an equivalent 
    reduced QBF and therefore does not affect correctness. 
    When the residual formula decomposes into components with disjoint 
    existential variables, their weighted counts multiply, since their 
    projection assignments are independent and literal weights are multiplicative. 
    Otherwise, branching on a projection variable $v \in \projset$ partitions the 
    projected assignments into two disjoint classes according to 
    whether $v$ is \true or \false. Hence, their combined weighted count is 
    $\weightfunc{v}\times  \cnt_1 + \weightfunc{\neg{v}}\times\cnt_2$, 
    where $\cnt_1$ and $\cnt_2$ are the counts returned by the two recursive calls. 

    Therefore, the initial call returns the sum of the weights of all 
    distinct projections of answer sets of $P$ onto $\projset$, which is exactly 
    $\pwmc{P}{\projset}{\weight}$
\end{proof}

\subsection{Proof of~\Cref{th:pasp}}
\begin{proof}
In 
$P\cup\probfacts^\vee$ each atom $a$ from  $\probfacts^\dagger$ appears in a disjunction $a;a^*$ with an empty body.
This means that every subset $S\subseteq \probfacts^\dagger$ is part of a model (a candidate AS) of $P\cup\probfacts^\vee$.   $\algoname(P\cup\probfacts^\vee, \probfacts^\dagger, \weight)$
will return the sum of the weights of models in $AS_{\probfacts^\dagger}(P\cup\probfacts^\vee)$. These are the worlds of $\probprogram$  with at least one AS and $1-\algoname(P\cup\probfacts^\vee, \probfacts^\dagger, \weight)$
is the sum of the weights of inconsistent worlds.

The constraint $\impl q$ added to $P\cup\probfacts^\vee$ removes from $AS_{\probfacts^\dagger}(P\cup\probfacts^\vee)$ the projection of AS where the query is true, thus a worlds is still counted if there 
exists one of its AS where the query is false. So $1-\algoname(P\cup\probfacts^\vee\cup \{\impl q\}, \probfacts^\dagger, \weight)$ is the weight of all the other worlds, those with 0 AS and those
where the query is true in all of its AS. i.e., $\lowerprob(q)$.
$\lowerprob^c(q)=\algoname(P\cup\probfacts^\vee, \probfacts^\dagger, \weight)-\algoname(P\cup\probfacts^\vee\cup \{\impl q\}, \probfacts^\dagger, \weight)$ is trivial from the definition 
$\lowerprob^c(q)$.
The constraint $\impl\lpnot q$ added to $P\cup\probfacts^\vee$ removes from $AS_{\probfacts^\dagger}(P\cup\probfacts^\vee)$ the projection of AS  where the query is false, thus a worlds is still counted if there 
exists one of its AS where the query is true and
$\upperprob(q)=\algoname(P\cup\probfacts^\vee\cup \{\impl \lpnot q\}, \probfacts^\dagger, \weight)$.    
\end{proof}

\section{Detailed QBF Formulation}
\noindent Recall that we have the QBF formula:
\begin{equation}
  \label{eq:qbf_eq_2}
  \begin{split}
  \qbfformula{P,\copyatom{V}} = &\exists \at{P} (\completion{P} \wedge\\
   &\forall \copyatom{V} [(\copyatom{V} < V) \longrightarrow \neg{\copyop{P}}])
   \end{split}
\end{equation}
Let's indicate with $V=\{x_1,\ldots,x_n\}$ the loop variables, with $Y$ the non loop variables and with  $\copyatom{V}=\{\copyatom{x}_1,\ldots,\copyatom{x}_n\}$ the copy loop variables.
Thus the formula becomes
\begin{equation}
  \label{eq:qbf_eq_3}
  \begin{split}
  \qbfformula{P,\copyatom{V}} = &\exists V,Y (\completion{P} \wedge\\
   &\forall \copyatom{V} [(\copyatom{V} < V) \longrightarrow \neg{\copyop{P}}])
   \end{split}
\end{equation}
The answer sets of $P$ are assignments over $V$ and $Y$ (or the variables in the first $\exists$ quantifier). 

The subset minimality $V' < V$ can be encoded as:
$$\bigwedge_{i} (x'_i\rightarrow x_i)\wedge \neg \bigwedge_{i}(x_i\rightarrow x'_i)$$
Now, $(\copyatom{V} < V) \longrightarrow \neg{\copyop{P}}$ can be encoded as
\begin{align*}
&\neg(\copyatom{V} < V)\vee \neg{\copyop{P}}=\\
&\neg(\bigwedge_{i} (x'_i\rightarrow x_i)\wedge \neg \bigwedge_{i}(x_i\rightarrow x'_i))\vee\neg{\copyop{P}}=\\
&\neg(\bigwedge_{i} (x'_i\rightarrow x_i))\vee \bigwedge_{i}(x_i\rightarrow x'_i)\vee  \neg{\copyop{P}}
\end{align*}
Let ${\copyop{P}}$ be
$${\copyop{P}}=\bigwedge_{i}x'_i \rightarrow x_i \wedge\bigwedge_{j} r_j$$
where $\{r_1,\ldots,r_m\}$ are the rules affected by the type 2 copy operation  and $r_j=b_j\rightarrow h_j$.
Then
\begin{small}
\begin{align*}
&(\copyatom{V} < V) \longrightarrow \neg{\copyop{P}}=\\
&\neg(\bigwedge_{i} (x'_i\rightarrow x_i))\vee \bigwedge_{i}(x_i\rightarrow x'_i)\vee \neg (\bigwedge_{i}x'_i \rightarrow x_i \wedge\bigwedge_{j} r_j)=\\
&\neg(\bigwedge_{i} (x'_i\rightarrow x_i))\vee \bigwedge_{i}(x_i\rightarrow x'_i)\vee \neg (\bigwedge_{i}x'_i \rightarrow x_i) \vee \bigvee_{j} \neg r_j=\\
&\neg(\bigwedge_{i} (x'_i\rightarrow x_i))\vee \bigwedge_{i}(x_i\rightarrow x'_i) \vee \bigvee_{j} \neg r_j=\\
&\bigvee_{i} \neg(x'_i\rightarrow x_i))\vee \bigwedge_{i}(x_i\rightarrow x'_i) \vee \bigvee_{j} \neg r_j=\\
&\bigvee_{i} (x'_i\wedge\neg x_i)\vee\bigwedge_{i}(x_i\rightarrow x'_i) \vee \bigvee_{j} \neg r_j=\\
&\bigvee_{i} (x'_i\wedge\neg x_i)\vee\bigwedge_{i}(x_i\rightarrow x'_i) \vee \bigvee_{j} (b_j \wedge \neg h_j)\\
\end{align*}
\end{small}

\begin{equation}
\label{tseitsin}
\begin{split}
    &f_i\leftrightarrow x'_i\wedge \neg x_i\\
    &g \leftrightarrow \bigwedge_{i}(x_i\rightarrow x'_i)\\
   & c_j \leftrightarrow \neg r_j\equiv c_j \leftrightarrow b_j\wedge \neg h_j\equiv c_j\leftrightarrow \bigwedge_{k}l_{jk}
\end{split}
\end{equation}
where $l_{jk}$ is a literal of clause $r_j$, negated if it's in the head.
So we get the big clause
\begin{align*}
\label{big_disj}
&\bigvee_{i}  f_i\vee g \vee \bigvee_{j} c_j
\end{align*}
plus the clauses for encoding the Tseitin's variables:
\begin{align*}
    &(\neg f_i\vee x'_i)\wedge (\neg f_i\vee \neg x_i)\wedge (\neg x'_i\vee x_i\vee f_i)\\
      &(\neg g_i\vee \neg x'_i)\wedge (\neg g_i\vee x_i)\wedge (x'_i\vee \neg x_i\vee g_i)\\  
    & \bigwedge_k(\neg c_j \vee l_{jk})\wedge (c_j\bigvee_{k} \neg l_{jk})
\end{align*}
We can improve on this using {\em Plaisted--Greenbaum} encoding~\cite{masina2023cnf}: if a Tseitsin {\em auxiliary variable} $t$ defined by $t\leftrightarrow \phi$ appears only positively in the other clauses, it suffices to include only the implication
\[
t \rightarrow\ \phi
\]
and omit the reverse direction, since the auxiliary variable $t$ is used only as a witness to satisfy a disjunction.
So Equation \ref{tseitsin} becomes:
\begin{equation*}
\begin{split}
    &f_i\rightarrow x'_i\wedge \neg x_i\\
    &g \rightarrow \bigwedge_{i}(x_i\rightarrow x'_i)\\
   &  c_j\leftrightarrow \bigwedge_{k}l_{jk}
\end{split}
\end{equation*}
yielding clauses
\begin{align*}
&(\neg f_i \vee x'_i)\ \wedge\ (\neg f_i \vee \neg x_i)\\
& \bigwedge_i \neg g \vee \neg x_i \vee x'_i\\
&\bigwedge_{b\in b_j}(\neg c_j \vee b)\ \wedge\bigwedge_{h\in h_j} (\neg c_j \vee \neg h).
\end{align*}
Let's count clauses:
\begin{itemize}
    \item For each loop atom $x_1$ to $x_n$, 
    \begin{itemize}
        \item the implications $f_i \rightarrow (x'_i\wedge \neg x_i)$ and $g_i \rightarrow (x_i\wedge \neg x'_i)$ contribute two clauses each, yielding $2  n$ clauses from the $f_i$ terms and $2  n$ clauses from the $g_i$ terms. 
    \end{itemize}
    \item For each rule $r_1$ to $r_m$,  the implication $c_j \rightarrow (b_j\wedge \neg h_j)$ contributes $\overline{k}$ clauses,  where $\overline{k}$ is the average number of literals in the rules.
    \end{itemize}
Finally, we add one clause for the top-level disjunction. Hence the total number of clauses is
\[
2  n + 2  n + m  \overline{k} + 1=4n+m  \overline{k} + 1.
\]

\section{An Example of QBF Encoding}
Consider program:
\begin{align*}
&r1=p0;p1\\
&r2=q0;q1\\
&r3=q0\impl w\\
&r4=q1\impl w\\
&r5=w\impl p0\\
&r6=w\impl p1,q1\\
&r7=\impl  \lpnot w
\end{align*}
The  loop variables are
$V=\{q1,w\}$
and the non loop ones are $Y=\{p0,p1,q0\}$.
Then
\begin{align*}
&\completion{P}=\\
&p0 \vee  p1\\
&q0 \vee  q1\\
&\neg w \vee  q0\\
&\neg w \vee  q1\\
&\neg p0 \vee  w\\
&\neg p1 \vee  \neg q1 \vee  w\\
&w\\
&\neg p0 \vee  \neg p1\\
&\neg p1 \vee  \neg p0\\
&\neg q0 \vee  \neg q1 \vee  w\\
&\neg q1 \vee  \neg q0 \vee  w\\
&\neg w \vee  p0 \vee  p1\\ 
&\neg w \vee  p0 \vee  q1\\
\end{align*}
and
\begin{align*}
&\copyop{P}= \\
&\neg q1'\vee  q1\\
&\neg w' \vee  w\\
&q0 \vee  q1'\\
&\neg w' \vee  q1'\\
&\neg p0 \vee  w'\\
&\neg p1 \vee  \neg q1' \vee  w'
\end{align*}
The Tseitsin 
auxiliary variables are defined by:
\begin{align*}
&f1\rightarrow  q1' \wedge  \neg q1\\
&f2\rightarrow  w' \wedge  \neg w\\
&g\rightarrow  (\neg q1 \wedge  q1') \wedge  (\neg w \wedge  w’)\\
&c1\rightarrow  \neg q0 \wedge  \neg q1'\\
&c2\rightarrow  w \wedge  \neg q1'\\
&c3\rightarrow  \neg p0 \wedge  \neg w'\\
&c4\rightarrow  p1 \wedge  q1' \wedge  \neg w'\\
\end{align*}
The QBF encoding of the program is:
\begin{align*}
&\exists q1,w\\
&\forall q1',w'\\
&\exists 
f1,   f2 ,  g ,  c1 ,  c2 ,  c3 ,  c4\\
&p0 \vee  p1\\
&q0 \vee  q1\\
&\neg w \vee  q0\\
&\neg w \vee  q1\\
&\neg p0 \vee  w\\
&\neg p1 \vee  \neg q1 \vee  w\\
&w\\
&\neg p0 \vee  \neg p1\\
&\neg p1 \vee  \neg p0\\
&\neg q0 \vee  \neg q1 \vee  w\\
&\neg q1 \vee  \neg q0 \vee  w\\
&\neg w \vee  p0 \vee  p1\\ 
&\neg w \vee  p0 \vee  q1\\
&f1 \vee  f2 \vee  g \vee  c1 \vee  c2 \vee  c3 \vee  c4\\
&\neg f1 \vee  q1'\\
&\neg f1 \vee  \neg q1\\
&\neg f2 \vee  w'\\
&\neg f2 \vee  \neg w\\
&\neg g \vee  \neg q1 \vee  q1’\\
&\neg g \vee  \neg w \vee  w’\\
&\neg c1 \vee  \neg q0\\
&\neg c1 \vee  \neg q1'\\
&\neg c2 \vee  w’\\
&\neg c2 \vee  \neg q1'\\
&\neg c3 \vee  p0\\
&\neg c3 \vee  \neg w'\\
&\neg c4 \vee  p1\\
&\neg c4 \vee   q1'\\
&\neg c4 \vee  \neg w'
\end{align*}

\end{document}